# Reversible Topotactic Transformation in Epitaxially Grown Few-Layer 1*T*-$TaTe_2$ Films

*Hayoon Im, Kyoungree Park, Hyobeom Lee, Seungrok Mun, Woojin Choi, Seha Lee, Donghyeon Kim, Haeyun Kim, Hyejin Ryu, Heung-Sik Kim, Zhi-Xun Shen, Choongyu Hwang*, Sung-Kwan Mo[*], and Jinwoong Hwang[*]*

Hayoon Im, Prof. Choongyu Hwang
Department of Physics, Pusan National University, Busan 46241, Korea.
E-mail: ckhwang@pusan.ac.kr

Kyoungree Park, Hyobeom Lee, Seungrok Mun, Woojin Choi, Seha Lee, Donghyeon Kim, Haeyun Kim, Prof. Jinwoong Hwang
Department of Semiconductor Physics and Institute of Quantum Convergence Technology, Kangwon National University, Chuncheon 24341, Korea.
E-mail: jwhwang@kangwon.ac.kr

Prof. Jinwoong Hwang
Multidimensional Genomics Research Center, Kangwon National University, Chuncheon 24341, Korea.

Kyoungree Park, Prof. Hyejin Ryu
Center of Semiconductor Technology, Korea Institute of Science and Technology, Seoul 02792, Korea.

Prof. Hyejin Ryu
Hanyang YK Intercollege, Hanyang University, Seoul 04763, Korea.

Prof. Hyejin Ryu
Department of Physics, Hanyang University, Seoul 04763, Korea.

Prof. Heung-Sik Kim
Department of Energy Engineering, Korea Institute of Energy Technology, Naju-si, 58330, Korea.

Prof. Zhi-Xun Shen
Geballe Laboratory for Advanced Materials, Department of Physics and Applied Physics, Stanford University, Stanford, CA 94305, USA.

Prof. Zhi-Xun Shen
Stanford Institute for Materials and Energy Sciences, SLAC National Accelerator Laboratory, Menlo Park, CA 94025, USA.

Dr. Sung-Kwan Mo
Advanced Light Source, Lawrence Berkeley National Laboratory, Berkeley, CA 94720, USA.
E-mail: skmo@lbl.gov

Keywords: transition metal dichalcogenide, tantalum ditelluride, topotactic transformation, angle-resolved photoemission spectroscopy, molecular beam epitaxy

**Topotactic transformations enable reversible structural and electronic reconfiguration while preserving long-range crystallographic registry, providing a powerful route for phase control in functional materials. Such transformations are well established in oxide systems via oxygen redox. In non-oxide chalcogenides, stoichiometry and vacancy control have also been used to access distinct structural and electronic phases. However, reversible recovery of the parent structural and electronic states through chalcogen removal and resupply remains challenging, because chalcogen loss can drive substantial compositional and structural reconstruction. Here, we report a reversible topotactic transformation in epitaxially grown $1T$-$TaTe_2$ films enabled by controlled tellurium (Te) redox. In-situ reflection high-energy electron diffraction (RHEED), angle-resolved photoemission spectroscopy (ARPES), and core-level measurements reveal that high-temperature annealing induces distinct structural and electronic reconstructions driven by Te desorption. At the same time, well-defined RHEED Bragg peaks are preserved, indicating retention of long-range epitaxial registry. Crucially, re-annealing under Te flux fully restores the original $1T$-$TaTe_2$ structure and electronic states, whereas annealing without Te does not. These findings establish Te redox as an effective control knob for reversible topotactic phase engineering in layered telluride films.**

The ability to reversibly transform crystal structures while preserving the underlying lattice framework offers a powerful strategy for controlling electronic phases in solids. Such transformations, known as topotactic transformations, enable access to metastable states and emergent functionalities without requiring complete structural reconstruction [1-3]. Because the crystallographic registry is largely retained, topotactic pathways can modify local bonding configurations, stoichiometry, carrier density, and symmetry with minimal disruption to the parent lattice and energetic hierarchy. This enables fast, low-temperature switching between different electronic and chemical states, which is considered crucial for solid-state batteries and catalysts [4-6]. The combination of structural continuity and electronic tunability makes topotactic transformation an especially powerful route for phase engineering in quantum materials as well, complementing approaches based on temperature, pressure, or electrostatic gating. The small changes in bonding, symmetry, and carrier density induced by the topotactic transformation can profoundly alter the electrical, chemical, and topological properties of the ground state [1]. In addition, topotactic transformations offer an attractive route to synthesis, particularly for epitaxial films and heterostructures, as they enable repeated phase switching while preserving lattice continuity, interface registry, and crystalline coherence [7-14].

To date, most experimentally established examples of reversible topotactic transformations are found in oxide systems, where oxygen ions can be reversibly inserted or removed via redox reactions [7-12]. In these materials, the high mobility and the multivalent chemical nature of oxygen naturally facilitate reversible lattice reconfiguration while preserving the cation framework [3,7-13]. A paramount example is the topotactic reduction of perovskite nickelates (e.g., $RNiO_3$, where R = Nd or Pr) into infinite-layer $RNiO_2$ [7]. This transformation selectively removes apical oxygen atoms, leading to a dramatic reorganization of the $3d$ orbital hierarchy and electronic reconstruction that ultimately triggers unconventional superconductivity [3,7,8]. Other topotactically engineered 3*d* transition metal oxides – such as cobaltite, ferrite, and manganite – have demonstrated that ordered oxygen-vacancy channels can reversibly control transition-metal valence, *d*-electron filling, coordination geometry, and magnetic exchange interactions, thereby enabling controllable metal–insulator transitions, magnetism, and electronic transport [9-14].

In non-oxide chalcogenides such as sulfides, selenides, and tellurides, stoichiometry and vacancy ordering provide additional routes for controlling structural and electronic phases [15-19]. Studies of transition metal dichalcogenides and Fe-based chalcogenides have demonstrated composition-driven structural transformations and reversible changes in vacancy order and electronic properties [19-21], although the reversible compositional changes in Fe-based chalcogenides mainly involve the metal sublattice [20,21]. In chalcogenides, however, the chalcogen sublattice is not merely a passive structural component but is directly involved in the low-energy electronic structure through strong metal–chalcogen orbital hybridization. Consequently, changes in chalcogen stoichiometry can modify charge transfer, local coordination, orbital hybridization, and lattice symmetry, all of which are key parameters governing charge density waves, metal–insulator transitions, excitonic states, and superconductivity [1-3]. In many cases, however, chalcogen depletion also drives substantial compositional reconstruction, permanent defect formation, phase separation, or structural degradation, making recovery of the parent state nontrivial [19,22-26].

Among non-oxide chalcogenides, tellurium (Te)-based compounds provide a particularly challenging yet promising platform for reversible topotactic control. Moving from sulfur (S) and selenium (Se) to Te, the chalcogen *p* orbitals become more spatially extended and polarizable, while the electronegativity decreases, resulting in softer metal-Te bonding and higher Te volatility [27–33]. These characteristics make Te stoichiometry especially influential for electronic reconstruction, because even modest Te removal can strongly perturb charge transfer, metal-Te hybridization, and local coordination [24-26]. At the same time, the weak bonding and volatile nature of Te make tellurides highly susceptible to substantial stoichiometric and structural changes upon Te loss. For example, controlled Te removal in ultrathin Pt tellurides drives transformations among several Pt-Te stoichiometric phases, while subsequent Te exposure can partially restore $PtTe_2$ layers without recovering the initial film as the same overall structural and compositional state [19]. Such behavior demonstrates the strong tunability of telluride phases through Te chemical potential, but also highlights the challenge of recovering the parent state after Te loss.

Here, we demonstrate a reversible topotactic transformation in epitaxially grown charge-ordered 1*T*-$TaTe_2$ films controlled by Te chemical environment and annealing temperature. By controlling the annealing temperature and time, we uncover new superstructures driven by Te desorption, accompanied by simultaneous reconstruction of superlattice periodicity and electronic structure. Most importantly, we show that the original charge-ordered states in 1*T*-$TaTe_2$ films can be fully restored by Te resupply under appropriate thermal conditions, establishing a reversible topotactic transformation in a telluride. Our results introduce Te redox as an effective and reversible control knob for phase engineering in chalcogenide thin films and open a route toward chemically driven topotactic manipulation of electronic phases in low-dimensional materials.

# Results

## Epitaxial growth and post-annealing temperature dependent structural evolution in 1*T*-$TaTe_2$ films

Monolayer (ML) 1*T*-$TaTe_2$ films were synthesized by molecular beam epitaxy (MBE) on a bilayer graphene (BLG) substrate, as schematically illustrated in **Figure 1a**. **Figures**

**1b** and **1c** show the Ta 4*f* and Te 4*d* core-level photoemission spectra of ML 1*T*-$TaTe_2$ films measured at 20 K after post-annealing at different temperatures in an ultra-high-vacuum (UHV) environment. As the post-annealing temperature ($T_{anneal}$) increases from 340 ˚C to 470 ˚C, both Ta 4*f* and Te 4*d* core-level peaks systematically shift toward lower binding energies, indicating changes in the local chemical environment [16,18]. No further shift is observed upon annealing above 470 ˚C, suggesting that the chemical modification saturates at higher temperatures.

**Figures 1d-f** present the reflection high-energy electron diffraction (RHEED) patterns acquired at room temperature for ML 1*T*-$TaTe_2$ films after annealing at 340 ˚C, 400 ˚C, and 500 ˚C, respectively. In all cases, sharp Bragg diffraction peaks (marked by black dashed lines) are clearly preserved at the same positions (**Figure 1g**). This demonstrates the retention of long-range epitaxial structure with a lattice constant of 3.70 ± 0.02 Å throughout the annealing process. In addition to the main Bragg peaks, weaker superstructure reflections (highlighted by red arrows) emerge between them, reflecting the formation of ordered superstructures upon annealing [34-37]. For $T_{anneal}$ = 340 ˚C, two faint diffraction streaks appear between adjacent Bragg peaks (**Figure 1d**), whereas four additional streaks are observed for $T_{anneal}$ = 400 ˚C (**Figure 1e**). These features are consistent with previous reports [37-39], where the coexistence of $3 \times 3$ and $\sqrt{13} \times \sqrt{13}$ charge-ordered phases is stabilized at 340 ˚C, while a $\sqrt{19} \times \sqrt{19}$ superstructure emerges at 400 ˚C. Upon further annealing at 500 ˚C, two faint diffraction features reappear between the main Bragg peaks (**Figure 1f**), reminiscent of the pattern observed at 340 ˚C.

A detailed line-profile analysis of the RHEED intensity distributions (**Figure 1g**) reveals that the superstructure peaks obtained after annealing at 340 ˚C (light blue) and 500 ˚C (navy) are clearly distinct in their positions and relative intensities. This difference indicates that the high-temperature annealing at 500 ˚C induces a new superstructure rather than a simple reversion to the low-temperature charge-ordered state. We note that annealing above 550 ˚C leads to irreversible decomposition of the $1T$-$TaTe_2$ film, most likely due to severe Te desorption, leaving residual Ta atoms that aggregate into islands on the BLG substrate (**Figure S1**, **Supporting Information**). Together, these results demonstrate that post-annealing temperature systematically modifies the local chemical environment and superstructure periodicity while preserving the long-range epitaxial lattice.

## Electronic reconstruction revealed by polarization-dependent ARPES

To elucidate how the structural evolution identified by core-level spectroscopy and RHEED manifests in the electronic structure, we performed *in-situ* polarization-dependent ARPES measurements. **Figure 2** displays ARPES intensity maps acquired along the K–Γ–K direction for ML $1T$-$TaTe_2$ films. The measurements were performed at 20 K using *s*-polarized (**Figures 2a-c**) and *p*-polarized photons (**Figures 2d-f**) after post-annealing at different temperatures. Since the photoemission intensity depends on the orbital character of the initial states through both the light polarization and the photoionization cross-section, the combination of *s*-polarized 55 eV and *p*-polarized 83 eV photons provides complementary access to the Ta 5*d* and Te 5*p* bands, respectively [40]. For $T_{\text{anneal}}$ = 340 ˚C and 400 ˚C, the *s*-polarized spectra (**Figures 2a** and **2b**) exhibit prominent hole-like bands near the Fermi energy ($E_F$). Although the overall band topology remains comparable between the two annealing temperatures, discernible changes are observed in the low-energy electronic structure. For $T_{\text{anneal}}$ = 400 ˚C, an additional spectral feature appears near Γ approximately 0.2 eV below $E_F$ and branches out from the main hole-like band. At the same time, the spectral weight approximately 1 eV below $E_F$ is noticeably suppressed compared with that of the $T_{\text{anneal}}$ = 340 ˚C sample. These changes are consistent with the modification of the superstructure periodicity observed in RHEED patterns upon increasing $T_{\text{anneal}}$ from 340 ˚C to 400 ˚C (**Figures 1d** and **1e**).

The evolution of the electronic structure becomes more evident in the *p*-polarized ARPES spectra. For $T_{\text{anneal}}$ = 340 ˚C (**Figure 2d**), a pronounced hole-like band with a maximum around 0.2 eV below $E_{\text{F}}$ and a relatively flat band near 0.6 eV below $E_{\text{F}}$ are observed. Upon annealing at $T_{\text{anneal}}$ = 400 ˚C (**Figure 2e**), the near $E_{\text{F}}$ hole-like feature is strongly suppressed, and an X-shaped band centered at Γ becomes more prominent at approximately 0.8 eV below $E_{\text{F}}$. Even though a weak remnant of this feature may already be present in the $T_{\text{anneal}}$ = 340 ˚C spectrum, its enhanced intensity and clearer dispersion at $T_{\text{anneal}}$ = 400 ˚C indicate a substantial redistribution of the spectral weight. These polarization-dependent features are in excellent agreement with previously reported electronic structures associated with the coexistence of $3 \times 3$ and $\sqrt{13} \times \sqrt{13}$ orders at lower annealing temperatures and the emergence of the $\sqrt{19} \times \sqrt{19}$ phase at higher temperatures [37,38], corroborating the RHEED analysis shown in **Figures 1d** and **1e**.

More pronounced electronic reconstruction emerges upon annealing at higher temperatures. For $T_{\text{anneal}}$ = 500 ˚C (**Figures 2c** and **2f**), the ARPES spectra are strongly modified in both *s*- and *p*-polarization geometries. In the *s*-polarized spectra (**Figure 2c**), the low-energy hole-like band observed at lower $T_{\text{anneal}}$ is replaced by multiple dispersive features near $E_{\text{F}}$, including intense spectral weight and additional bands at higher binding energies. In the *p*-polarized spectra (**Figure 2f**), the band structure is also substantially reorganized near $E_{\text{F}}$ and several distinct bands appear between approximately 0.5 and 2 eV below $E_{\text{F}}$. These changes not only indicate a substantial reorganization of the electronic states beyond the previously reported charge-ordered phases in ML 1*T*-$TaTe_2$ [37-39], but also establish that the higher-temperature annealed phase corresponds to a distinct electronic state.

The corresponding Fermi surface maps (**Figures 2g-i**) further visualize this reconstruction. At $T_{\text{anneal}}$ = 340 ˚C and 400 ˚C, the intensity at $E_{\text{F}}$ is mainly confined near the Γ point, resulting in a spot-like topology (**Figures 2g** and **2h**). In contrast, after annealing at 500 ˚C, the Fermi surface develops extended petal-like shapes with additional Fermi-level spectral weight away from Γ (**Figure 2i**). These changes indicate a substantial reconstruction of the low-energy electronic structure, involving a modification of the Fermi surface topology and/or band filling. Importantly, despite the drastic electronic reconstruction, the Fermi surface retains the overall hexagonal symmetry of the Brillouin zone (**Figure S2**, **Supporting Information**). Together with the persistence of streaky RHEED Bragg patterns (**Figure 1g**), this suggests that the high-temperature-annealed state preserves long-range crystalline order and remains structurally connected to the parent ML $1T$-$TaTe_2$ lattice framework [3,7-13].

## Evolution of the high-temperature phase and thickness dependence

To examine how the high-temperature phase obtained at $T_{\text{anneal}}$ = 500 ˚C is stabilized, we systematically investigated the evolution of the electronic structure of ML $1T$-$TaTe_2$ film by varying both $T_{\text{anneal}}$ and annealing time. A noticeable deviation from the electronic structure for $T_{\text{anneal}}$ = 400 ˚C (**Figure 3a**) first appears when the annealing temperature reaches 470 ˚C (**Figure S3, Supporting Information**). After annealing at 470 ˚C for 1 hour (h) (**Figure 3b**), the ARPES spectra become significantly broadened over the entire energy range, indicating a loss of spectral coherence. Concomitantly, a new spectral feature emerges around 2 eV below $E_{\text{F}}$, signaling the onset of a distinct electronic configuration.

When the annealing time at 470 ˚C is increased to 3 h (**Figure 3c**), the electronic structure displays marked differences from that of the $T_{\text{anneal}}$ = 400 ˚C film. The ARPES spectra become substantially sharper, and the newly developed band features are more clearly resolved near $E_F$, indicating that the system has reached a more stabilized electronic state. This pronounced sharpening demonstrates that prolonged annealing time is essential to complete the transformation at this temperature, suggesting that the transformation is governed not only by temperature but also by kinetic processes associated with structural and/or chemical rearrangements.

Further increasing the annealing temperature to 500 ˚C accelerates the evolution of the electronic structure. After annealing at 500 ˚C for only 1 h (**Figure 3d**), the ARPES spectra already exhibit sharper and more well-defined features than those observed after annealing at 470 ˚C for the same annealing time. Notably, extending the annealing time at 500 ˚C to 3 h (**Figure 3e**) does not introduce noticeable additional changes in either band dispersion or spectral linewidth (**Figure S4, Supporting Information**). This indicates that the electronic structure has already reached a saturated, stable configuration. These observations demonstrate that higher annealing temperature enables rapid stabilization of the high-temperature state.

The combined annealing temperature- and time-dependent results indicate that the emergence of the high-temperature state cannot be described simply as an instantaneous temperature-driven equilibrium phase transition. In such a transition, one would expect the electronic structure to change primarily once a critical temperature is reached, with a relatively weak dependence on the annealing duration at that temperature [40-42]. In contrast, our ARPES results show that the electronic structure continues to evolve with annealing time: the high temperature state bands become sharp and well-defined only after sufficiently prolonged annealing, as evidenced in **Figures 3a-e**.

Importantly, this behavior is not restricted to the ML limit. As shown in **Figures 3f-i**, epitaxially grown 2 ML and 3 ML $1T$-$TaTe_2$ films annealed under comparable conditions ($T_{anneal}$ = 500 ˚C for 3 h) exhibit electronic reconstruction qualitatively similar to that observed in ML films (**Figure S5, Supporting Information**). While subtle differences arising from interlayer coupling are present, the essential features of the high-temperature electronic structure are preserved across different thicknesses. This thickness-independent behavior demonstrates that the high $T_{\mathrm{anneal}}$-induced reconstruction is an intrinsic response of epitaxial $1T$-$TaTe_2$ films, rather than an effect dominated by substrate proximity or reduced dimensionality [17-19,37].

# Discussion

## Nature of the high-temperature topotactic phase

Having shown that high-temperature annealing induces a well-defined structural and electronic reconstruction while preserving long-range epitaxial registry, we next consider the nature of the transformed phase. A previous study assigned the high-temperature-annealed $TaTe_2$ phase to a $1H$-derived $2 \times 2$ superstructure [38]. However, several aspects of our results suggest that the present high-temperature state is distinct from a complete $1T$-to-$1H$ polytype transformation. First, the core-level spectra (**Figures 1b** and **1c**) show continuous and systematic binding-energy shifts rather than abrupt spectral changes or the emergence of well-separated chemical components as would be expected for a substantial polytype conversion [18]. Second, the RHEED patterns retain the main Bragg lines, the overall epitaxial registry throughout the transformation (**Figure 1g**), indicating that the film remains structurally connected to the parent lattice framework. Moreover, the two additional diffraction features observed in the high-temperature phase (**Figure 1f**) do not match those expected for a simple $1H$-derived $2 \times 2$ superstructure. Third, first-principles calculations for the $1H$ phase do not reproduce the characteristic ARPES features observed in the high-temperature-annealed films (**Figure S6**, **Supporting Information**). Although the precise Te stoichiometry cannot be determined from the core-level spectra without detailed structural information, our results suggest Te deficiency in the high-temperature phase. We therefore considered 1*T*- and 1*H*-derived $Ta_2Te_3$ models, but neither reproduces the characteristic ARPES features (**Figures S8 and S9, Supporting Information**). To examine possible ordered Te-deficient structures more systematically, we further considered several ordered Te-vacancy configurations with different periodicities and compared their calculated diffraction and electronic structures with the experimental RHEED and ARPES results (**Figures S10–S14, Supporting Information**). Most of the vacancy configurations produce additional diffraction features that are not observed experimentally, although some of their calculated electronic structures show partial similarities to the measured ARPES spectra. A $Ta_2Te_3$-based model reproduces the characteristic q, 2q, and 4q RHEED streak positions and exhibits relatively flat bands near some of the experimentally observed ARPES features. However, no single structural model considered here simultaneously reproduces the full set of experimental RHEED and ARPES observations.

Instead, the structural and electronic reconstruction at $T_{\text{anneal}}$ = 500 ˚C suggests a Te-deficiency-mediated topotactic transformation rather than a conventional temperature-driven phase transition alone, given the requirement for either an elevated annealing temperature or a prolonged annealing time. The emergence of the petal-like Fermi surface after $T_{\text{anneal}}$ = 500 °C, shown in **Figure 2i**, provides further evidence that the high $T_{\text{anneal}}$-induced phase involves a Te-stoichiometry-driven reconstruction of the low-energy electronic structure. Compared with the spot-like Fermi surface observed at lower annealing temperatures (**Figures 2g** and **2h**), the 500 ˚C-annealed films exhibit additional Fermi-level spectral weight away from Γ, indicating a redistribution of electron density and/or a substantial modification of band filling. Such an evolution is consistent with Te deficiency introduced during high-temperature annealing due to the easy desorption of Te at elevated temperatures [19,22–26]. In a simple ionic picture, Te removal can act as electron doping to the Ta-derived bands [43], which is consistent with the appearance of additional Fermi-level spectral weight in the high-temperature state. However, the observed electronic reconstruction cannot be described as a simple rigid-band shift, which is another indication that the Te loss is accompanied by topotactic reorganization of the Ta–Te framework, as reflected in $T_{anneal}$ -dependent RHEED evolution (**Figures 1d–g**). Since Te orbitals strongly hybridize with Ta $5d$ states and participate in the charge-ordered electronic structure of $1T$-$TaTe_2$, Te deficiency is expected to simultaneously modify local coordination, Ta–Te hybridization, lattice distortion, and charge-order periodicity. Therefore, the petal-like Fermi surface likely reflects a combined effect of carrier-density modification and topotactic lattice/electronic reconstruction induced by Te loss.

Although the precise atomic configuration of the high-temperature phase remains to be fully determined, our experimental observations provide crucial information about its microscopic identity. The sharp, well-defined ARPES bands indicate that the transformed state retains a high degree of electronic coherence rather than forming a disordered or amorphous degradation product. This is further supported by the persistence of streaky RHEED patterns, which suggests that long-range epitaxial registry is preserved after high-temperature annealing. The expanded theoretical comparison therefore supports an ordered Te-deficient reconstruction while indicating that the transformed phase cannot yet be uniquely assigned to a specific atomic or Te-vacancy configuration. At the same time, the strong reconstruction of the band dispersion and Fermi surface demonstrates that the transformation is not a minor perturbation of the pristine charge-ordered phases, but corresponds to a distinct electronic state. While detailed local coordination and vacancy arrangements require further real-space structural characterization, the high-temperature phase is best understood as a crystalline, topotactic state stabilized within the $1T$-$TaTe_2$ lattice framework, rather than as an irreversible decomposition product or a fully reconstructed polytype.

## Recovery of charge-ordered phases via Te chemical potential control

Having established that the high-temperature phase remains structurally connected to the parent $1T$-$TaTe_2$ framework, we next consider whether this Te-deficient state represents a reversible topotactic transformation. If the transformation is controlled by Te deficiency rather than irreversible decomposition, replenishing Te under an adequate chemical environment should recover the original charge-ordered phases. To examine this possibility, we performed a series of re-annealing experiments under controlled Te supply as summarized in **Figure 4**: After the formation of $TaTe_{2-\delta}$ at high temperature, the films were subsequently annealed at lower temperatures either under a Te flux or in the absence of it.

When the $TaTe_{2-\delta}$ film was annealed at 340 ˚C under a Te flux, the diffraction signatures characteristic of the low-temperature charge-ordered states re-emerged (**Figure 4a**). In particular, additional superstructure reflections corresponding to the coexistence of the $3 \times 3$ and $\sqrt{13} \times \sqrt{13}$ reconstructions were recovered, consistent with the states stabilized at this temperature in pristine epitaxial $1T$-$TaTe_2$ films (**Figure 1d**). The $TaTe_{2-\delta}$ film re-annealed at 400 ˚C under Te flux results in a restoration of the $\sqrt{19} \times \sqrt{19}$ superstructure (**Figure 4b**), which is known to be the dominant charge-ordered state after annealing at this temperature (**Figure 1e**) [37,38]. This observation demonstrates that the recovered structural phases are mainly sensitive to the re-annealing temperature, provided that sufficient Te is supplied. The reappearance of the same temperature-dependent phase sequence observed in pristine $1T$-$TaTe_2$ films indicates that Te supply does not merely passivate defects but also reinstates the intrinsic thermodynamic hierarchy of charge-ordered states in $1T$-$TaTe_2$ films.

In stark contrast, when the $TaTe_{2-\delta}$ film is annealed at the same temperature without Te supply, no recovery of the original superstructures is observed (**Figure 4c**). The diffraction patterns remain unchanged, and the film remains locked in the $TaTe_{2-\delta}$ configuration, even after prolonged annealing. Consistent with the RHEED measurements, follow-up ARPES results further support that the low-annealing-temperature electronic structures are recovered only under Te flux, whereas the Te-deficient phase persists in the absence of Te supply (**Figure S15, Supporting Information**). This controlled experiment clearly reveals that thermal annealing alone is insufficient to reverse the transformation and that the recovery from $TaTe_{2-\delta}$ to the pristine charge-ordered states in 1*T*-$TaTe_2$ requires an external Te reservoir.

## Reversible Te redox topotaxy as an anion-mediated phase-engineering route

The Te-flux-dependent recovery described above changes how chalcogen non-stoichiometry should be viewed in epitaxial 1*T*-$TaTe_2$ films. In many transition metal dichalcogenides (TMDCs), post-annealing under UHV conditions has been used to access unconventional structural and electronic states, but chalcogen loss induced by thermal treatment can also lead to irreversible degradation, disorder, defect ordering, or uncontrolled structural transformation [19,22–26]. In contrast, our results demonstrate that post-annealing under UHV can serve as a controlled pathway for accessing distinct Te-deficient phase. Te desorption in epitaxially grown 1*T*-$TaTe_2$ films drives the formation of a well-ordered superstructure stabilized under the present annealing conditions, distinct from the structural phases found in the standard Ta-Te binary system, which is typically limited to $TaTe_2$ and $TaTe_4$ [44]. This observation suggests that pushing the system into a Te-deficient regime can activate coherent rearrangements of the Ta sublattice and stabilize exotic phases that are absent from the conventional phase diagram. Another interesting example of such process can be found in the quasicrystalline phase hosting unconventional superconductivity in bulk $Ta_{1.6}Te$ [45-48]. These results establish post-annealing under UHV as a powerful phase-engineering strategy, in which controlled Te desorption kinetics enable access to emergent electronic and structural states via non-equilibrium pathways.

The successful restoration of the characteristic charge-ordered states of $1T\text{-}TaTe_2$ films upon Te resupply further establishes this process as a reversible topotactic transformation involving the recovery of specific structural and electronic states. The ability to switch between the pristine charge-ordered states ($3 \times 3$, $\sqrt{13} \times \sqrt{13}$, and $\sqrt{19} \times \sqrt{19}$) and $TaTe_{2-\delta}$ while preserving the macroscopic epitaxial registry highlights the crucial role of the Te anion as a chemically active, reversible control knob. This concept is reminiscent of oxygen-vacancy engineering in transition-metal oxides, where reversible anion insertion and removal have been widely used to tune carrier density, lattice symmetry, orbital occupancy, metal-insulator transitions, magnetism, and interfacial conductivity without destroying the parent cation framework [9-12].

In tellurides, however, Te stoichiometry control offers a more sensitive, chemically distinct route for phase engineering because Te orbitals strongly contribute to the low-energy electronic structure and mediate charge transfer, local coordination, orbital hybridization, and charge-order periodicity [17,25,42]. Therefore, reversible Te removal and resupply provide a materials engineering tool that goes beyond defect control: topotactic phase-switching that reshapes the electronic ground state while maintaining crystalline coherence and interface compatibility. By demonstrating a controlled Te redox cycle in epitaxial $1T\text{-}TaTe_2$, our work establishes Te chemical potential as an effective control parameter for reversible topotactic phase engineering in a layered telluride and provides a platform for chemically programmable electronic phases in chalcogenide quantum materials [19,22–26,49].

## Conclusion

We have demonstrated a reversible topotactic transformation in epitaxially grown $1T$-$TaTe_2$ films enabled by precise control of post-annealing temperature and Te chemical potential. By combining core-level spectroscopy, RHEED, and polarization-dependent ARPES measurements, we show that high-temperature annealing under UHV conditions induces pronounced structural and electronic reconstruction accompanied by Te desorption, while long-range epitaxial registry is preserved. Crucially, the transformed Te-deficient state is not terminal: re-annealing under a Te flux fully restores the original structural and electronic signatures of $1T$-$TaTe_2$, establishing chemical potential-driven reversibility. Our results demonstrate that chalcogen deficiency can be transformed from an irreversible degradation mechanism into an active control knob for phase engineering, establishing layered tellurides as a viable platform for reversible, chemically programmable electronic structures in low-dimensional materials.

## Experimental Section

*Thin film growth*: $1T$-$TaTe_2$ thin films were grown by molecular beam epitaxy (MBE) on epitaxial bilayer graphene on 6*H*-SiC(0001) substrate in an ultra-high-vacuum (UHV) environment at the HERS endstation of Beamline 10.0.1, Advanced Light Source, Lawrence Berkeley National Laboratory. The base pressure of the MBE chamber was $5 \times 10^{-10}$ torr. High-purity Ta (99.9%) and Te (99.999%) were evaporated from an *e*-beam evaporator and a standard Knudsen effusion cell, respectively. The Te flux was calibrated using a quartz crystal microbalance (QCM) to an equivalent deposition rate of approximately 0.05 Å $s^{-1}$, corresponding to a Ta:Te flux ratio of about 1:30, and the substrate temperature was held at 340 ˚C for monolayer (ML) and 400 ˚C for multilayer $1T$-$TaTe_2$ films during the growth. For the recovery experiments, the Te flux was kept identical to that used during film growth. This yields the growth rate of 30 minutes per ML monitored by *in-situ* RHEED. We conducted *in-situ* RHEED measurements with a high voltage of 20 kV throughout the growth process. RHEED images were captured at room temperature after the post-annealing processes.

*In-situ ARPES measurement*: The epitaxially grown $1T$-$TaTe_2$ thin films were directly transferred without leaving the UHV environment into the ARPES analysis chamber for the measurement at the HERS endstation of Beamline 10.0.1, Advanced Light Source, Lawrence Berkeley National Laboratory. ARPES data were taken at 20 K using a Scienta R4000 analyzer at a base pressure of $2 \times 10^{-11}$ torr. The photon energy was set at 55 eV for *s*-polarization and 83 eV for *p*-polarization with energy and angular resolutions of 15-25 meV and 0.1˚, respectively. The spot size of the photon beam on the sample was ~100 µm × 100 µm.

## Supporting Information

Supporting Information is available from the Wiley Online Library or from the author.

## Acknowledgements

This research used resources of the Advanced Light Source, which is a DOE Office of Science User Facility under contract no. DE-AC02-05CH11231. The work at the SIMES/Stanford is supported by the U.S. Department of Energy, Office of Basic Energy Sciences, Division of Materials Sciences and Engineering, under Contract No. DE-AC02-76SF00515. J.H. acknowledges financial support from the National Research Foundation of Korea (NRF) grant funded by the Korean government (MSIT) (RS-2023-00280346), GRDC (Global Research Development Center) Cooperative Hub Program through the NRF funded by the Ministry of Science and ICT (MSIT) (RS-2023-00258359), and the Global-Learning & Academic research institution for Master’s, Ph.D students and Postdocs (G-LAMP) program (RS-2023-00301850). C.H. acknowledges financial support from NRF grant funded by the Ministry of Science and ICT (RS-2026-25563775, RS-2025-25453111), the Korea Basic Science Institute (National Research Facilities and Equipment Center) grant funded by the Ministry of Education (RS-2024-0043534, RS-2021-NF000587). H.R. acknowledges financial support from NRF grant funded by the Korea government (MSIT) (No. 2020R1A5A1016518). H.I. acknowledges financial support from 2025 BK21 Four Graduate School Innovation Support funded by Pusan National University (PNU-Fellowship program).

## Declaration of Generative AI and AI-Assisted Technologies

During the preparation of this manuscript, the authors used ChatGPT (OpenAI) to assist with language editing and improving the clarity, organization, and wording of selected parts of the text. All AI-assisted outputs were critically reviewed, revised, and verified by the authors. The authors take full responsibility for the final content of the manuscript.

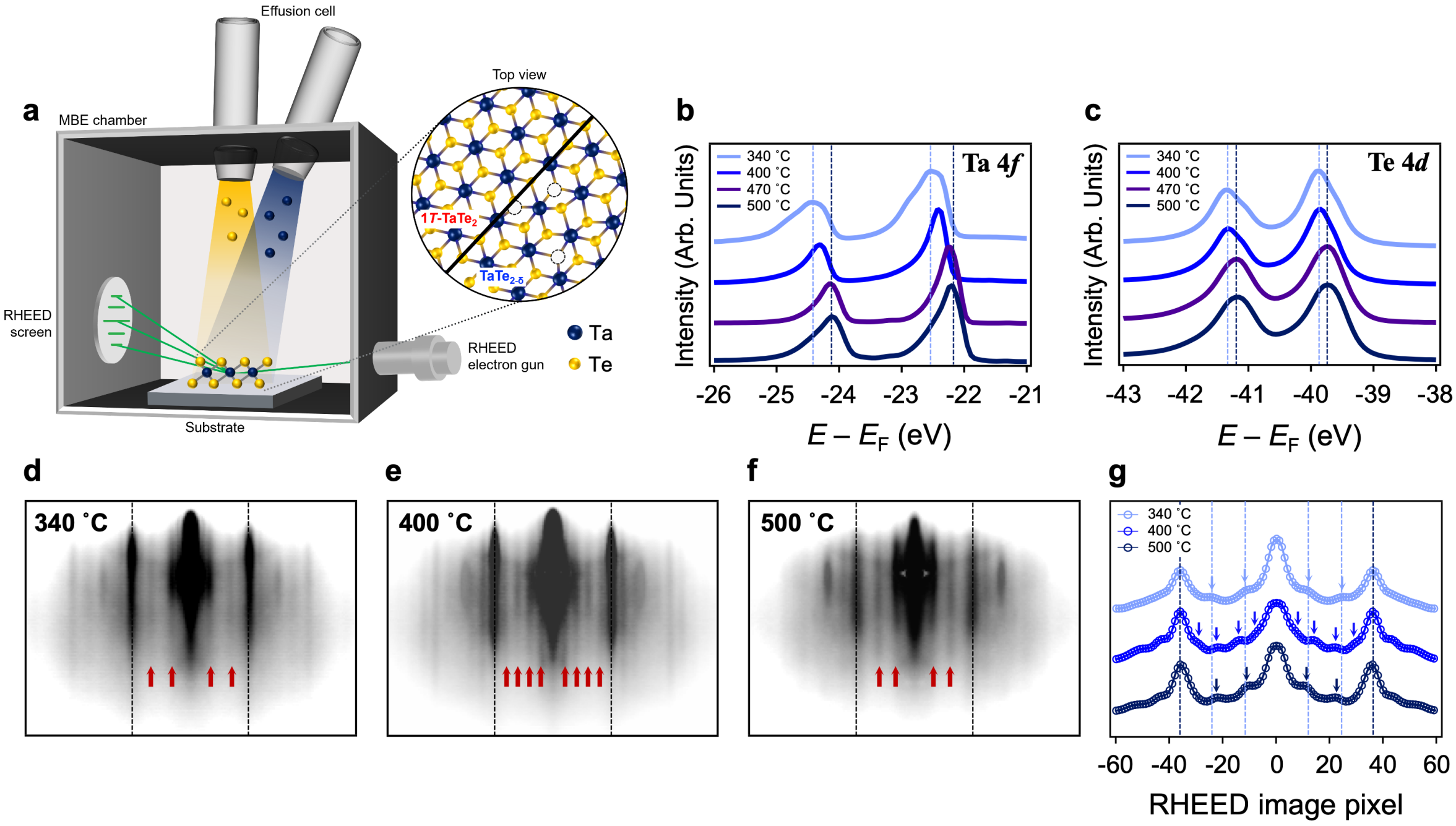

**Figure 1. Growth and structural transformations of epitaxially grown monolayer (ML) $1T$-$TaTe_2$ films**. (a) Schematic illustration of the molecular beam epitaxy (MBE) growth of ML $1T$-$TaTe_2$ films. The inset depicts the top-view atomic structure of pristine ML $1T$-$TaTe_2$ and a schematic top view of the transformed Te-deficient $TaTe_{2-\delta}$ phase. (b,c) Temperature-dependent Ta 4*f* (b) and Te 4*d* (c) core-level spectra measured at 20 K using 100 eV photons after post-annealing at 340 ˚C (light blue), 400 ˚C (blue), 470 ˚C (purple), and 500 ˚C (navy). (d-f) Corresponding RHEED patterns taken at room temperature acquired after post-annealing at 340 ˚C (d), 400 ˚C (e), and 500 ˚C (f). Red arrows highlight superstructure streaks. (g) Line profiles extracted from the RHEED images. The arrows indicate the position of the superstructure streaks after post-annealing at 340 ˚C (light blue), 400 ˚C (blue), and 500 ˚C (navy).

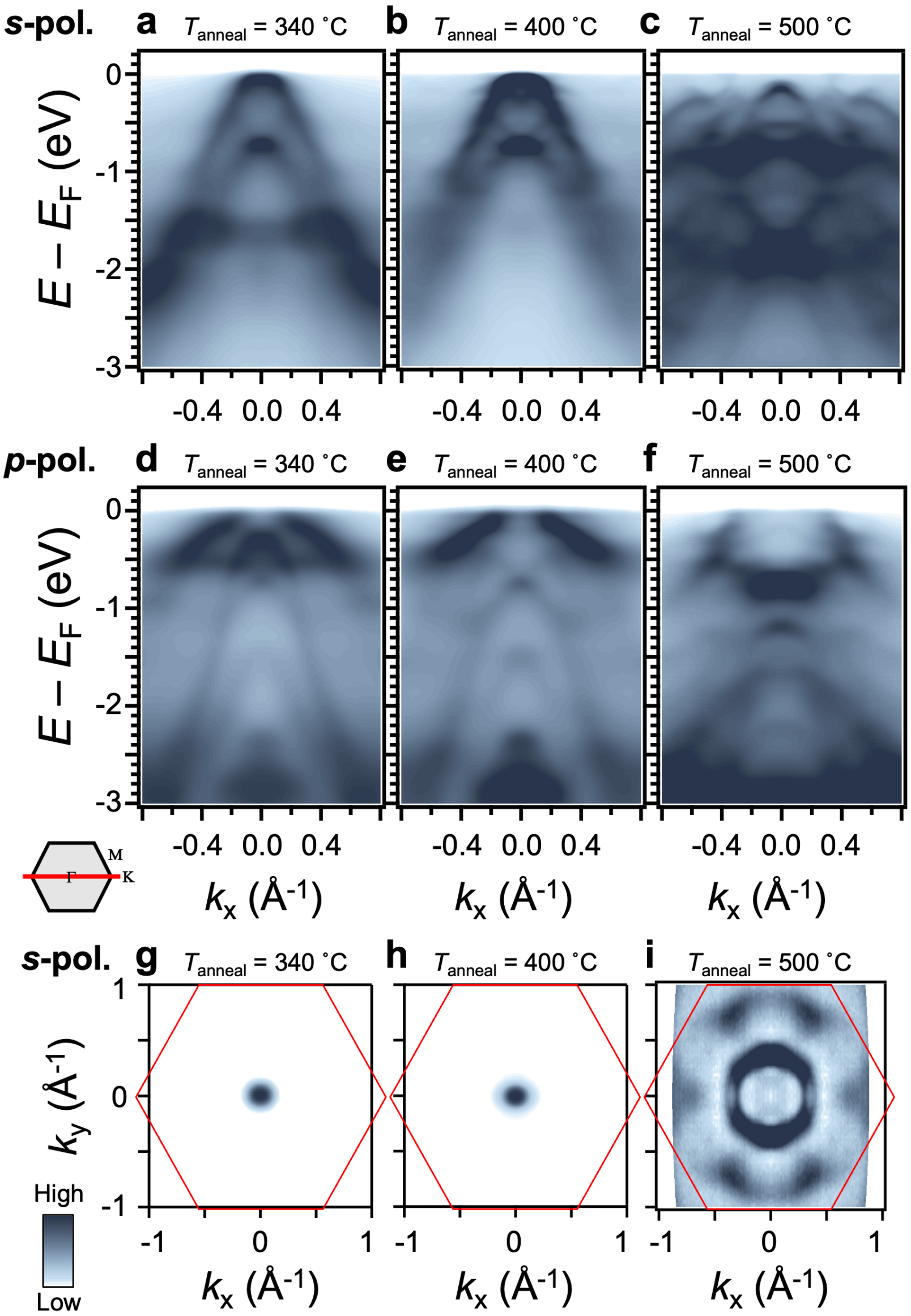

**Figure 2. Polarization-dependent ARPES band structures and Fermi surface evolution of $T_{anneal}$-dependent ML 1*T*-$TaTe_2$.** (a-c) ARPES band dispersions of ML 1*T*-$TaTe_2$ measured along the K–Γ–K direction at 20 K with *s*-polarized 55 eV photons after post-annealing at 340 ˚C (a), 400 ˚C (b), and 500 ˚C (c). (d-f) Corresponding ARPES spectra measured along the K–Γ–K direction at 20 K with *p*-polarized 83 eV photons after post-annealing at 340 ˚C (d), 400 ˚C (e), and 500 ˚C (f). (g-i) Fermi surface maps ($E - E_F = 0$ eV) obtained with *s*-polarized 55 eV photons for annealing temperatures of 340 ˚C (g), 400 ˚C (h), and 500 ˚C (i). Red hexagon indicates the Brillouin zone of ML 1*T*-$TaTe_2$.

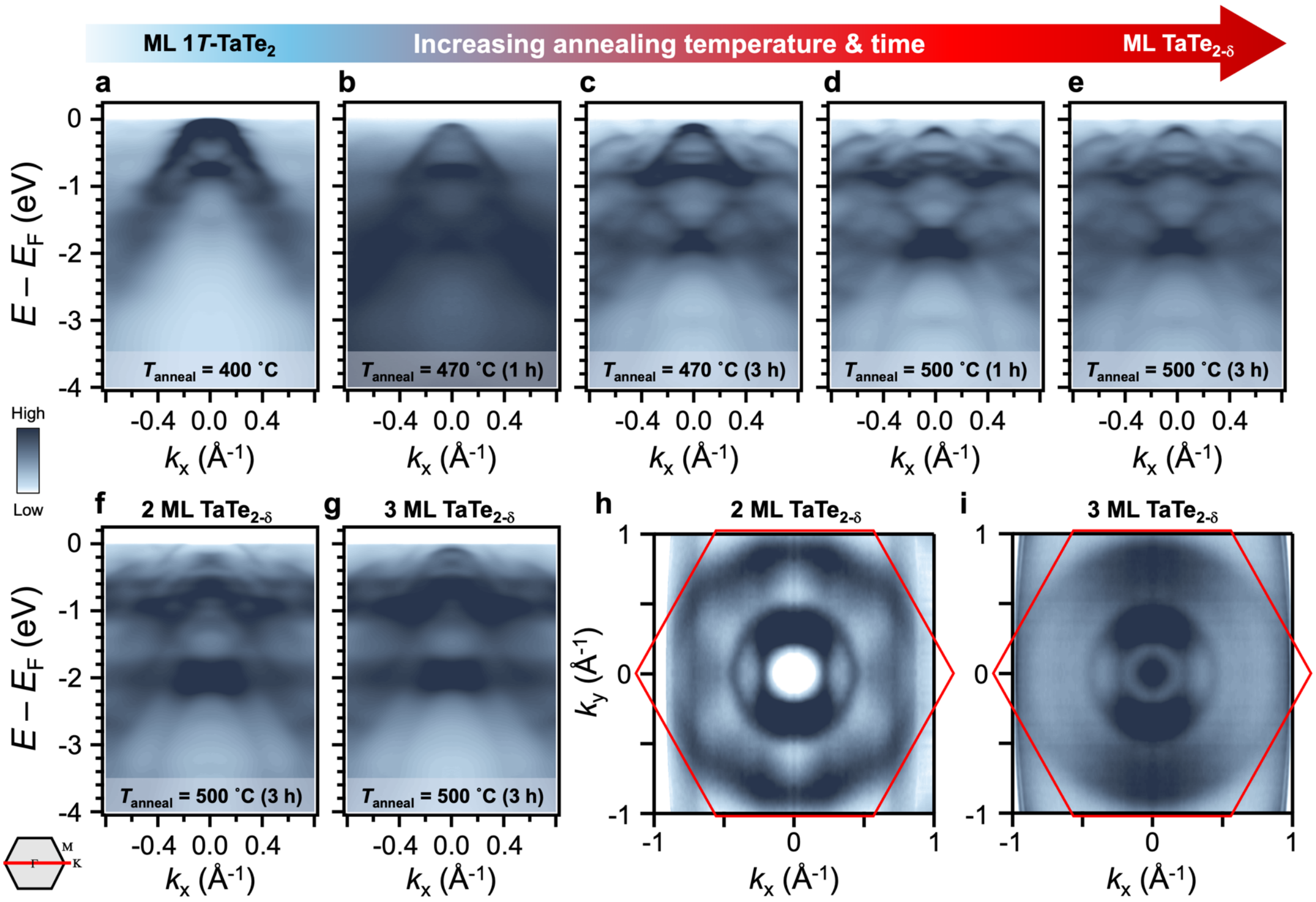

**Figure 3. Stabilization of a high-temperature electronic state by controlling annealing temperature and time**. (a-e) ARPES intensity maps of ML 1*T*-$TaTe_2$ measured along K–Γ–K direction with *s*-polarized 55 eV photons after systematic variation of post-annealing temperature and annealing time. (f,g) ARPES band dispersions of 2 ML (f) and 3 ML (g) $TaTe_{2-δ}$ films after annealing 1*T*-$TaTe_2$ films at 500 ˚C for 3 h. (h,i) Corresponding Fermi surface maps for 2 ML (h) and 3 ML (i) $TaTe_{2-δ}$ films. Red hexagon indicates the Brillouin zone.

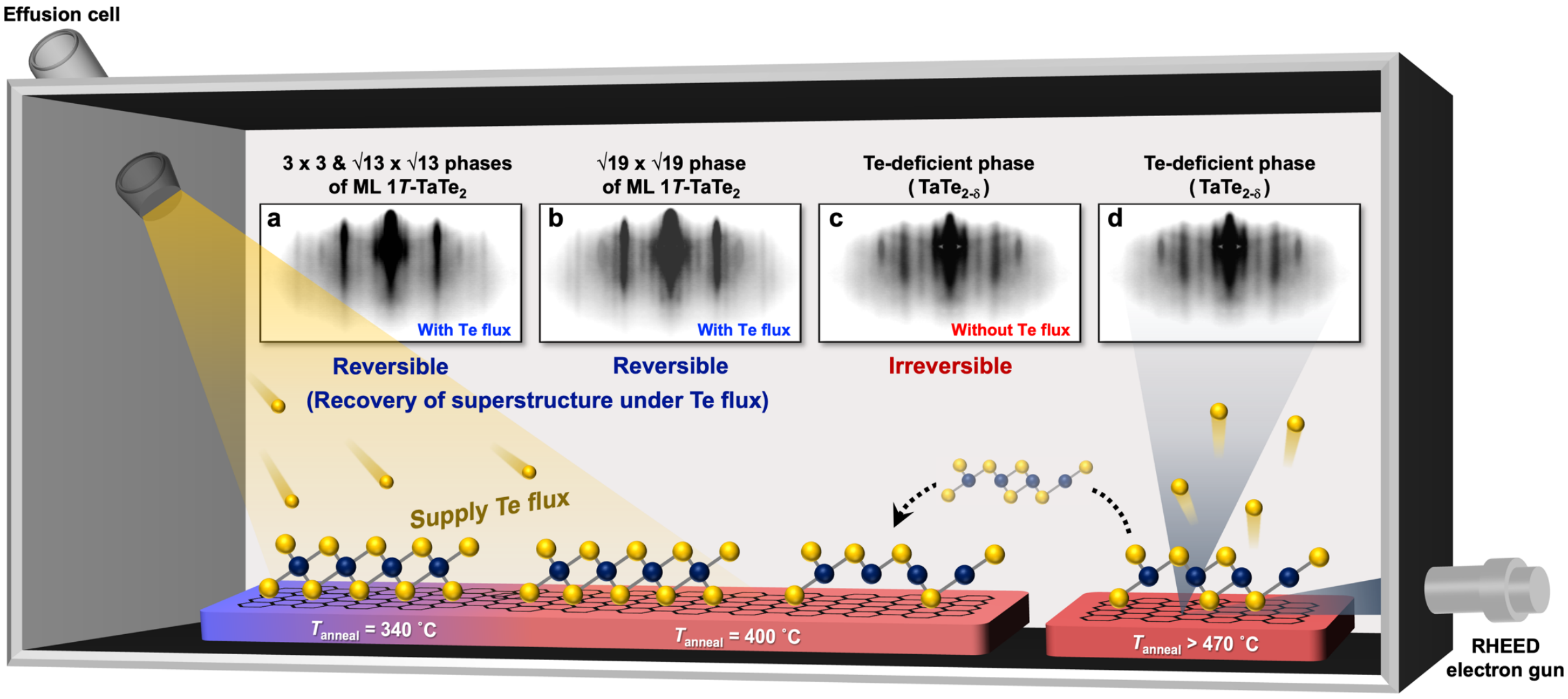

**Figure 4. Reversible topotactic transformation controlled by Te environment**. Schematic summary of the reversible topotactic transformation in epitaxially grown ML 1*T*-$TaTe_2$ controlled by Te environment. (a-b) RHEED images acquired during re-annealing of the Te-deficient phase ($TaTe_{2-\delta}$) under Te flux. Recovery of the combined $3 \times 3$ and $\sqrt{13} \times \sqrt{13}$ phases at 340 ˚C (a) and the $\sqrt{19} \times \sqrt{19}$ phase (b) at 400 ˚C, demonstrating reversibility when Te is resupplied. (c) RHEED pattern acquired during re-annealing without Te flux, showing an irreversible $TaTe_{2-\delta}$ that cannot be restored by thermal cycling alone. (d) RHEED image for $TaTe_{2-\delta}$. The lower schematic illustrates the atomistic picture of Te desorption at high temperature and subsequent lattice healing under Te flux, highlighting Te redox as the key control parameter enabling reversible topotactic transformation.